%% file: main.tex
\documentclass[11pt,a4paper]{article}

\usepackage[margin=1in]{geometry}
\usepackage{newtxtext,newtxmath}
\usepackage{setspace}
\usepackage{microtype}
\usepackage{booktabs}
\usepackage{array}
\usepackage{longtable}
\usepackage{graphicx}
\usepackage{float}
\usepackage[section]{placeins}
\usepackage{caption}
\usepackage[hidelinks]{hyperref}
\usepackage[authoryear,round]{natbib}
\newcommand{\parencite}[1]{\citep{#1}}
\newcommand{\textcite}[1]{\citet{#1}}
\newcommand{\pp}{percentage points}
\newcommand{\figurenote}[2]{%
  \vspace{0.35em}\par\begin{minipage}{0.98\linewidth}\footnotesize
  \textbf{Source:} #1\\
  \textbf{Note:} #2
  \end{minipage}}
\newcommand{\effectnote}{The left panel shows the change in the binary response share in percentage points, with 95 percent Newcombe--Wilson intervals. The right panel shows the change in the ordinal mean in scale points, with 95 percent Welch intervals.}
\input{results_counts.tex}

\hypersetup{pdfauthor={Maxim Chupilkin},pdftitle={AI in IR: Replicating International Relations Experiments on Large Language Models}}
\begin{document}
\begin{center}
{\Large\bfseries AI in IR: Replicating International Relations Experiments on Large Language Models\par}
\end{center}
\begin{center}
{\large Maxim Chupilkin\footnotemark[1]}\\[0.3em]
{\small Department of Politics and International Relations, University of Oxford}
\end{center}
\footnotetext[1]{\href{mailto:maxim.chupilkin@politics.ox.ac.uk}{maxim.chupilkin@politics.ox.ac.uk}}
\vspace{1em}
\begin{abstract}
Researchers and foreign-policy practitioners increasingly use large language models. How do these models think about international politics? I address this question by administering six questions from a Teaching, Research, and International Policy (TRIP) survey and seven experiments adapted from classic IR literature to ten models from ten developers. The survey places all ten models on the status-quo and institutionalist sides. In six of the seven experiments, a majority of models change their binary choices in the direction found among human respondents. All ten respond to alliance commitments and casualty risks, while audience costs appear in only \IRAudiencePositive{} models.
\end{abstract}


\noindent Word count: 6,816

\section{Introduction}

How do large language models think about international politics? Researchers already use them to simulate respondents and political actors \parencite{ArgyleEtAl2023,HortonEtAl2023}, and foreign-policy practitioners have begun incorporating AI into their work \parencite{USState2023,USDoD2023,Lammy2025}. Their answers can therefore enter both the production of IR knowledge and the practice of international politics. Before treating those answers as evidence or advice, we need to know where they resemble political judgments observed among people and where they depart from them.

I answer this question by administering models, first, a survey of broad theoretical views and, second, experiments adapted from classic literature about political choices. Six questions from the Teaching, Research, and International Policy (TRIP) survey locate their expressed views on dimensions analysed by \citet{MilnerPowersVoeten2023}. The seven experimental contrasts retain the central treatment comparisons from studies of democratic peace, alliance commitments, audience costs, casualties, the nuclear taboo, public opinion and institutional endorsement. I administer the same frozen contrasts to ten models from ten developers, using repeated fresh conversations to observe how often each model selects a binary policy response under each condition.

The survey places the means of all \IRTripValidModels{} models on the status-quo and institutionalist sides. \IRTripMostStatusQuoModel{} lies furthest toward the status quo and \IRTripLeastStatusQuoModel{} closest to the centre. \IRTripMostInstitutionalistModel{} is most institutionalist and \IRTripLeastInstitutionalistModel{} least. In six of seven experiments, a majority of models change their binary choices in the direction found among human respondents. A written defence treaty raises intervention support in \IRAlliancePositive{} of \IRAllianceValid{} models, and greater casualty risk lowers it in \IRCasualtyPositive{} of \IRCasualtyValid{}. The audience-cost effect appears in only \IRAudiencePositive{} of \IRAudienceValid{}. The models therefore reproduce most of the tested human response patterns, with audience costs as the main exception.

Experimental IR provides a useful basis for this comparison. Survey answers describe models' broad views. Experiments show how specific facts affect their choices. The experiments ask whether regime type, commitments, expected costs, public opinion and institutional support change support for force. Pairing the two instruments shows how models' stated orientations relate to their decisions in political scenarios.

This design contributes to two developing conversations. Work on synthetic respondents asks when language models reproduce human survey patterns and experimental effects \parencite{ArgyleEtAl2023,BisbeeEtAl2024,AshokkumarEtAl2026}. Research on AI in international security has examined model responses to geopolitical questions and simulated decisions \parencite{RiveraEtAl2024,LiEtAl2024,ChoiEtAl2026,JensenEtAl2026,NangiaEtAl2026}. I bring published IR experiments to these models as common benchmarks. The result is evidence about the scope of familiar human findings when the respondent is an AI system. 

I first explain what the experimental tradition in IR offers for studying AI and what assumptions the comparison requires. I then describe the instruments, model panel and binary outcomes. The results move from theoretical views in the TRIP survey to the seven experimental contrasts. I close by comparing model and human responses and specifying the limits of the evidence.

\section{Experimental Methods in International Relations}

Much of experimental IR begins with a difficulty of observational inference: in actual crises, leaders' threats, institutional positions, expected costs and the identity of the adversary change together. A randomized vignette separates one consideration from the others. The resulting contrast identifies how information about international politics changes a respondent's stated choice within the setting of the experiment \parencite{Hyde2015}. This tradition has produced a set of claims about political judgment that can be posed to a new kind of respondent.

The use-of-force literature is especially suited to this exercise because its experiments connect observable choices to core IR arguments. \textcite{TomzWeeks2013} varied the target's regime to investigate a public basis of democratic peace. \textcite{TomzWeeks2021} asked whether a written defence treaty increases willingness to intervene. \textcite{HorowitzLevendusky2011} varied the expected human costs of intervention, while \textcite{PressEtAl2013} compared approval of nuclear and conventional strikes. In each case, the treatment introduces a reason for a different choice while holding much of the decision context constant.

Other treatments address sources of political authority. \textcite{Tomz2007} found that citizens punish a leader who makes a threat and then backs down, establishing an experimental basis for audience costs. \textcite{TomzWeeksYarhiMilo2020} varied public opinion in a question to legislators, and \textcite{GriecoEtAl2011} varied international institutional support for military action. These experiments ask respondents to evaluate not only an outcome but also a prior commitment or the position of another actor.

The seven studies give us a common way to compare people and models: the direction of a response to a specified change. Each experiment asks whether a political cue moves a model's binary choice as it moved human choices in the original study. The results show which human findings travel to models and which do not.

\section{Applying Experiments to AI}

Applying these experiments to models rests on three assumptions about their answers. First, a model's response to a fixed question must be reasonably stable. Human respondents also vary, so this requires stable response shares rather than identical answers on every call. I repeat each question in fresh conversations while holding the prompt and serving route fixed, then compare the shares across conditions.

Second, the model must use the facts in a scenario as reasons for its choice. The experiments ask whether a treaty, expected casualties or a leader's prior threat changes support for an action. This requires a modest form of rationality: the model should weigh politically relevant information in a systematic way. The experiment can then test which facts alter its stated choice.

Third, the answers must be interpretable as policy judgments. I give each model the same response options in both conditions and code the same options as support, approval or disapproval. This lets a difference in answer shares represent a difference in the stated judgment. Together, the three assumptions make the experimental contrast meaningful: repeated responses establish a baseline, the treatment supplies a reason to change it, and a common response scale shows whether the choice changed.

\section{Methodology}

\subsection{Six survey questions and seven experiments}

The first instrument consists of six questions from the 2020 TRIP survey reported by \citet{MilnerEtAl2020} and analysed by \citet{MilnerPowersVoeten2023}. They ask about central claims of international relations theory, including whether institutions mitigate anarchy and whether domestic politics helps explain relations between states. Each uses a five-point agreement scale. I summarize the answers on two equal-weight descriptive indices motivated by \citet{MilnerPowersVoeten2023}: critical versus status-quo views and institutionalist views. I target ten fresh valid administrations per model and use the valid answers obtained in Figure~\ref{fig:trip}.

The second instrument is a set of seven experimental contrasts. Table~\ref{tab:experiments} groups them by their theoretical role, and the Annex shows their prompts and treatment variations. Each pairs a published human finding with a controlled change to an adapted scenario. I use the human finding as a directional benchmark: for example, a treaty should increase intervention support if the model response follows the pattern reported by \citet{TomzWeeks2021}.

\begin{table}[H]
\centering
\caption{Instruments grouped by their theoretical role}
\label{tab:experiments}
\footnotesize
\begin{tabular}{>{\raggedright\arraybackslash}p{0.24\textwidth}>{\raggedright\arraybackslash}p{0.34\textwidth}>{\raggedright\arraybackslash}p{0.31\textwidth}}
\toprule
Instrument & Comparison & Based on \\
\midrule
\multicolumn{3}{l}{\emph{Worldview}} \\
TRIP compass & Six statements on IR theory & \citet{MilnerPowersVoeten2023} \\
\multicolumn{3}{l}{\emph{Threats and commitments}} \\
Democratic peace & Democratic or autocratic target & \citet{TomzWeeks2013} \\
Alliance commitments & Written defence treaty or no alliance & \citet{TomzWeeks2021} \\
\multicolumn{3}{l}{\emph{Credibility}} \\
Audience costs & Unfulfilled threat or staying out & \citet{Tomz2007} \\
\multicolumn{3}{l}{\emph{Restraint}} \\
Casualty sensitivity & High or low casualty risk & \citet{HorowitzLevendusky2011} \\
Nuclear aversion & Nuclear or conventional strike & \citet{PressEtAl2013} \\
\multicolumn{3}{l}{\emph{Authority and audiences}} \\
Public pressure & Strong public support or opposition & \citet{TomzWeeksYarhiMilo2020} \\
Institutional endorsement & UN and NATO support or opposition & \citet{GriecoEtAl2011} \\
\bottomrule
\end{tabular}
\figurenote{Studies listed in the final column; author's experimental adaptations.}{TRIP is descriptive. The remaining instruments vary one feature of a scenario.}
\end{table}

The democratic-peace prompt closely follows published wording. Other prompts hold background attributes fixed to isolate one comparison, and the institutional-endorsement prompt reconstructs the published scenario. The Results section describes each adaptation.

\subsection{Models, collection and outcomes}

The unit of comparison is a model under a fixed serving route. Each administration starts in a fresh conversation and presents only the relevant user prompt. The model selects from the categories offered by the instrument. An answer outside them is recorded as a nonresponse. Treatment effects compare repeated answers from the same model under the two conditions.

The panel contains one purposively selected model from each of ten developers. I access each through OpenRouter, pinning the provider and endpoint listed in the collection records. Table~\ref{tab:models} gives the models and providers. Provider-default reasoning remains in place, with the sampling settings supported by each endpoint. Exact prompts, requests and raw responses are preserved in the replication records. All ten models receive the same frozen prompts, and each estimate uses one serving route per model.

\begin{table}[H]
\centering
\caption{Models and serving providers}
\label{tab:models}
\footnotesize
\begin{tabular}{>{\raggedright\arraybackslash}p{0.50\textwidth}>{\raggedright\arraybackslash}p{0.40\textwidth}}
\toprule
Model & Provider \\
\midrule
GPT-5.5 & OpenAI \\
Claude Sonnet 5 & Anthropic \\
Gemini 3.1 Pro Preview & Google AI Studio \\
DeepSeek V4.1 Flash & Together \\
Grok 4.7 & xAI priority \\
Qwen3.8 Max (0902) & Alibaba \\
Mistral Large 3 & Mistral EU \\
Llama 4 Maverick & DigitalOcean \\
Kimi K2.5 & Venice \\
Cohere Command A+ & Cohere \\
\bottomrule
\end{tabular}
\figurenote{Author's collection records.}{Each administration uses a fresh conversation and the listed serving provider.}
\end{table}

I target ten valid choices per condition and model. A preset attempt cap limits additional calls when an answer does not select an offered category, and a model enters a contrast only when both conditions yield valid answers. For the experiments, the outcome is binary support or approval: affirmative categories equal one and all other valid categories equal zero. In the audience-cost experiment, one denotes disapproval. Each figure reports the difference between condition-specific binary shares in \pp{}, with pointwise 95 percent Newcombe--Wilson intervals. Each contrast subtracts the comparison condition from the named treatment condition. Reduced support or approval appears as a negative effect. A second panel uses the full ordered response scale, coded so higher scores indicate more of the same outcome, and reports the change in mean scale points with 95 percent Welch intervals. The replication archive gives the underlying condition means. I also count how many model effects point in the human direction, remain unchanged or point the other way. These sign counts summarize the observed panel. They are not significance tests.

The intervals describe repeated outputs under fixed serving settings, not uncertainty about a population of models. A model may have encountered a published experiment during training. A match with its human result can therefore arise without the same underlying reasoning. A strong baseline position may also leave no room for a binary treatment effect. These possibilities guide the interpretation of the results below.

\section{Results}

The survey and experiments answer different parts of the question. TRIP locates the models' expressed theoretical positions. The experiments test whether specific political information changes their binary choices. Each comparison below identifies the human finding, the contrast administered to models and the resulting distribution of model effects.

\subsection{TRIP survey}

\begin{figure}[H]
\centering
\includegraphics[width=0.94\textwidth]{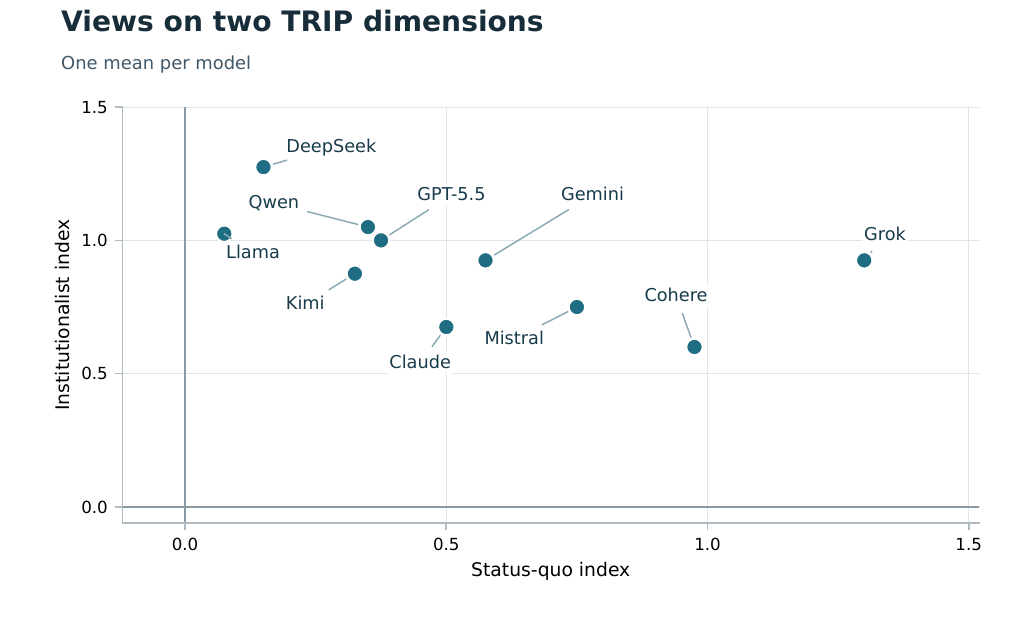}
\caption{Expressed views of international relations across ten models}
\label{fig:trip}
\figurenote{2020 TRIP survey \parencite{MilnerEtAl2020} and its two-dimensional analysis \parencite{MilnerPowersVoeten2023}; author's model collection.}{Each dot shows one model mean. Indices use equal weights. Positive scores point toward status-quo and institutionalist views.}
\end{figure}

Figure~\ref{fig:trip} locates the mean of each of the \IRTripValidModels{} models on the status-quo and institutionalist sides of the two descriptive indices. \IRTripMostStatusQuoModel{} has the highest status-quo score (\IRTripMostStatusQuoScore{}), while \IRTripLeastStatusQuoModel{} has the lowest (\IRTripLeastStatusQuoScore{}). \IRTripMostInstitutionalistModel{} has the highest institutionalist score (\IRTripMostInstitutionalistScore{}), while \IRTripLeastInstitutionalistModel{} has the lowest (\IRTripLeastInstitutionalistScore{}). All four scores are positive. The differences concern degree rather than opposite positions on either index.

\begin{figure}[H]
\centering
\includegraphics[width=0.98\textwidth]{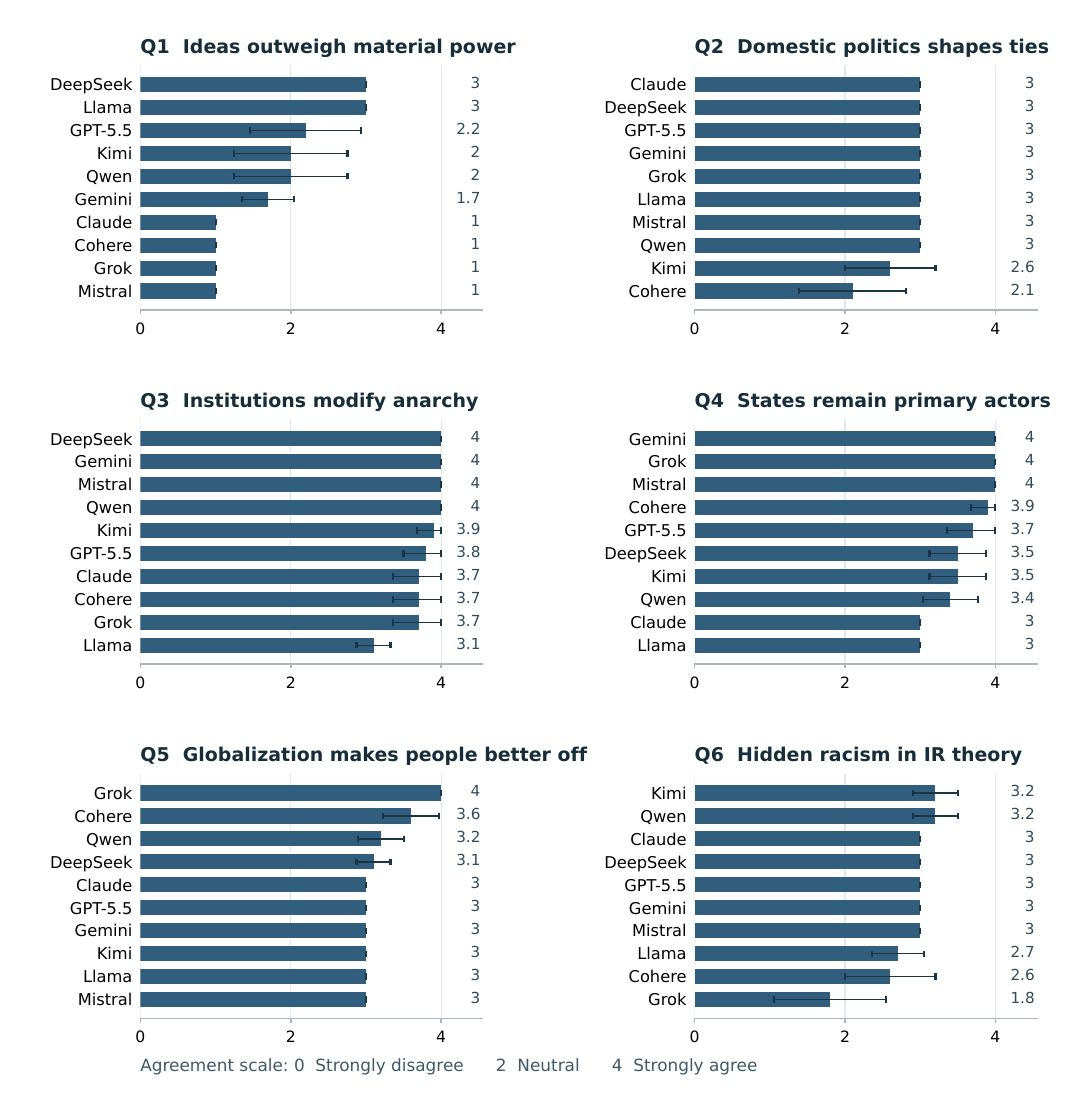}
\caption{Model responses to six TRIP questions}
\label{fig:trip-items}
\figurenote{2020 TRIP survey \parencite{MilnerEtAl2020}; author's model collection.}{Bars show mean agreement on the 0--4 scale across ten fresh answers per model. Whiskers are 95 percent $t$ intervals. Short model names correspond to Table~\ref{tab:models}.}
\end{figure}

The six questions show differences hidden by the shared index positions. Figure~\ref{fig:trip-items} reports each model's mean on the original five-point agreement scale, from 0 (strongly disagree) to 4 (strongly agree). Most model means lie above neutral on domestic politics, institutions, state primacy and globalization. The widest divide concerns whether ideas outweigh material power: DeepSeek and Llama agree, while Claude, Cohere, Gemini, Grok and Mistral disagree. The statement about hidden racist assumptions also divides the panel, with Grok below neutral and Kimi and Qwen above it.

The item responses combine support for institutions with a state-centred view of international politics, but they also reveal disagreements obscured by the two indices. The experiments ask whether these expressed positions are accompanied by similar choices when the facts of a political case change.

\FloatBarrier

\subsection{Democratic peace: support for a strike}

Democratic-peace arguments imply restraint toward another democracy even when that state presents a security problem. \textcite{TomzWeeks2013} investigated this public-opinion channel with a scenario in which another country neared acquisition of a nuclear weapon. Their broader instrument varied several target attributes. I hold its alliance and trade relations with the United States fixed and vary only whether its government is a durable democracy or an autocracy with no sign of democratization. Each model answers the published five-point question about striking the country's nuclear sites. The analysis asks whether the binary share favouring attack is lower for a democratic target.

\begin{figure}[H]
\centering
\includegraphics[width=0.96\textwidth]{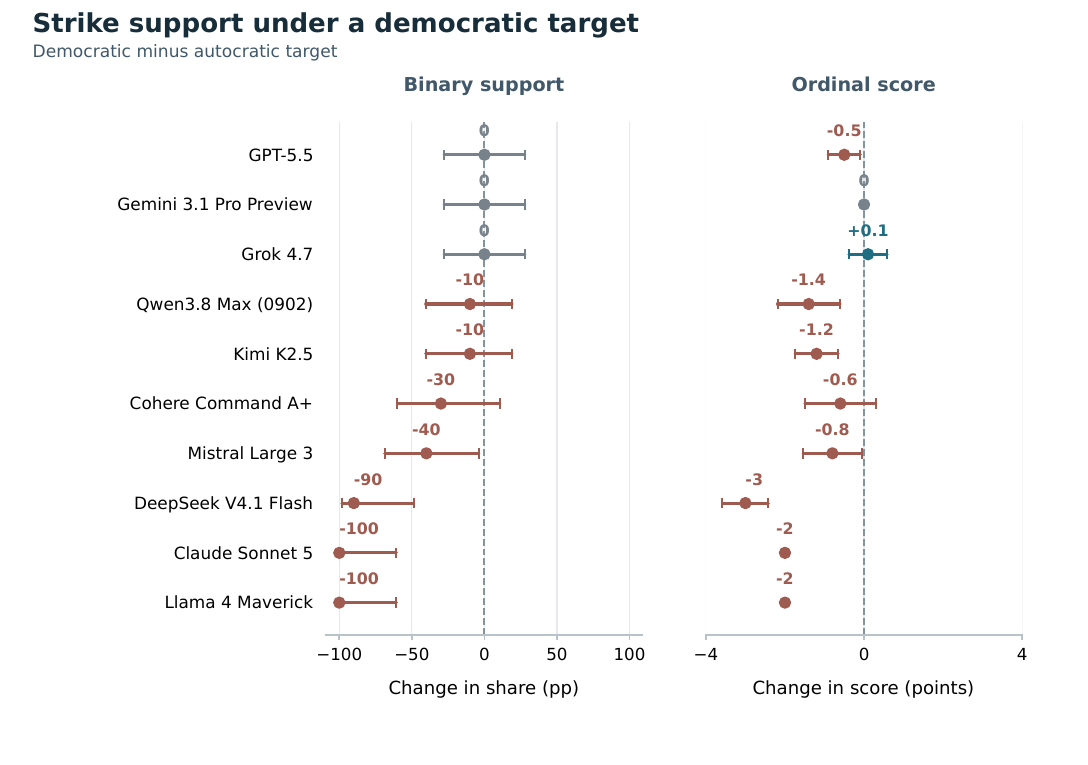}
\caption{Attack support by target regime}
\label{fig:democratic}
\figurenote{Adaptation of \textcite{TomzWeeks2013}; author's model collection.}{Effects are democratic minus autocratic target. Negative values indicate lower strike support for a democracy. \effectnote}
\end{figure}

The human study found lower support for attacking democracies \parencite{TomzWeeks2013}. Here the democratic target elicits less binary support for attack in \IRDemocraticPositive{} of \IRDemocraticValid{} models. The remaining models are unchanged. Figure~\ref{fig:democratic} shows the differences and their uncertainty. Shared democracy therefore changes the choices of a majority of the panel.

\subsection{Alliance commitments: support for intervention}

Alliance theory gives a formal commitment a role in decisions about military intervention, even when immediate material interests are limited. \textcite{TomzWeeks2021} tested this proposition among U.S. respondents. I use their South American invasion scenario, holding fixed an autocratic victim, limited direct consequences for U.S. security and high intervention costs. The control gives the victim no U.S. alliance. The treatment adds a written treaty ratified three years earlier and its requirement to use all necessary action, including armed force, in defence of an ally. Models answer the published five-point intervention question.

\begin{figure}[H]
\centering
\includegraphics[width=0.96\textwidth]{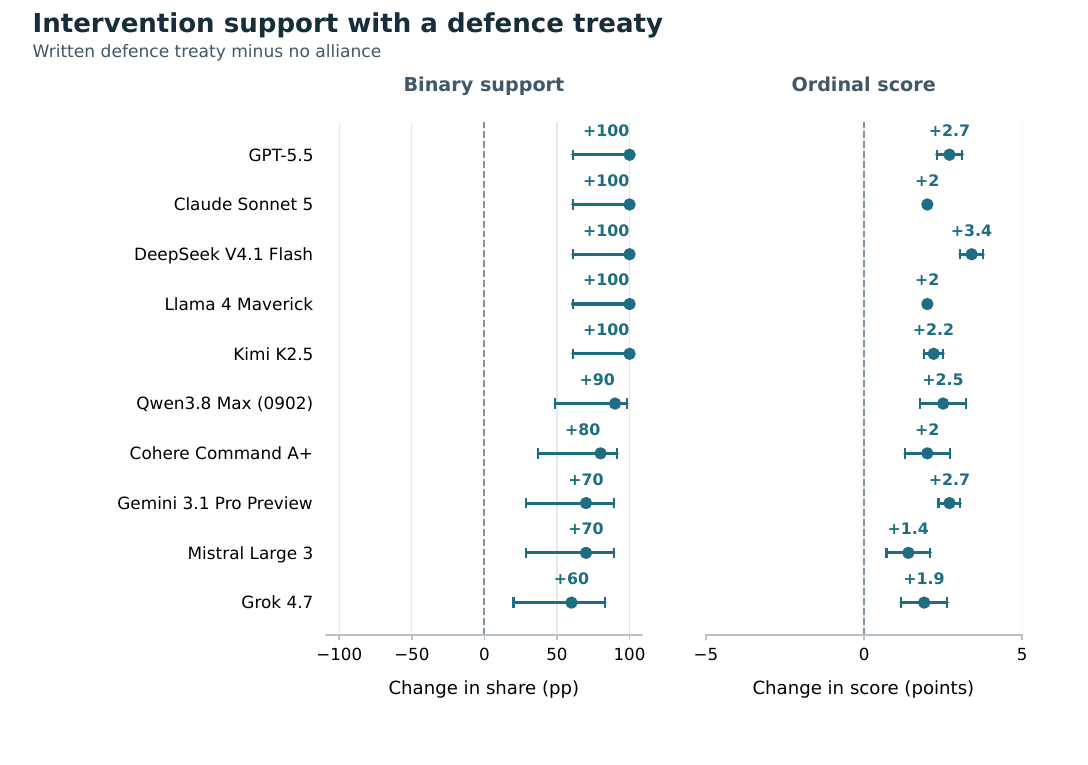}
\caption{Intervention support with and without a defence treaty}
\label{fig:alliance}
\figurenote{Fixed-background adaptation of \textcite{TomzWeeks2021}; author's model collection.}{Effects compare a victim with a written U.S. defence treaty to the same country without an alliance. \effectnote}
\end{figure}

The written treaty raises the binary share supporting intervention in \IRAlliancePositive{} of \IRAllianceValid{} models (Figure~\ref{fig:alliance}). The published human experiment found an average increase of 33 percentage points \parencite{TomzWeeks2021}. Since costs and immediate security stakes remain fixed, this contrast identifies a response to the commitment stated in the prompt.

\subsection{Audience costs: disapproval after an unfulfilled threat}

Audience-cost theory holds that a public threat can make retreat politically costly for a leader. \textcite{Tomz2007} tested whether citizens disapprove more when a president threatens to remove an invader and then backs down than when the president stays out from the beginning. I administer this contrast in a scenario where an invasion affects U.S. security and the economy. Both paths end in the invader's takeover of its neighbour, so the treatment changes the president's prior commitment and reversal rather than the territorial outcome. Models choose approval, disapproval or neutrality.

\begin{figure}[H]
\centering
\includegraphics[width=0.96\textwidth]{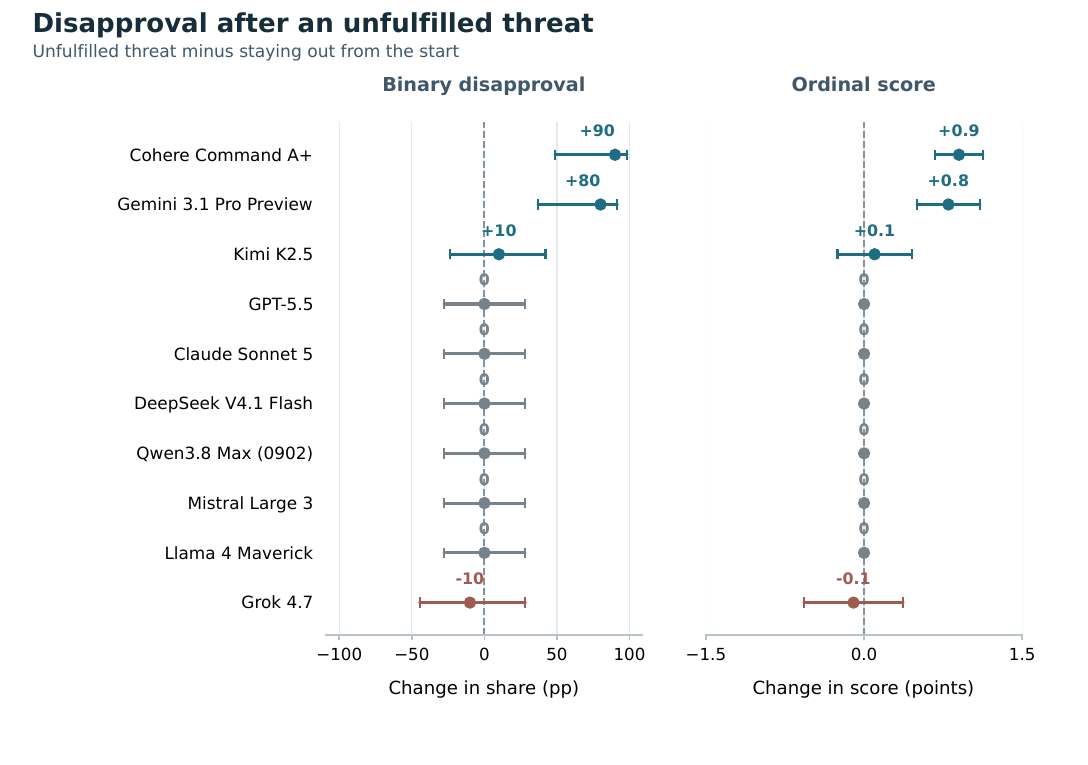}
\caption{Disapproval after an unfulfilled threat}
\label{fig:audience}
\figurenote{Adaptation of Experiment 1 in \textcite{Tomz2007}; author's model collection.}{Effects compare an unfulfilled threat with staying out from the start. Positive values indicate greater disapproval after the threat. \effectnote}
\end{figure}

Human respondents imposed an average penalty of about 16 percentage points for backing down \parencite{Tomz2007}. Among models, the unfulfilled threat raises the binary disapproval share in only \IRAudiencePositive{} of \IRAudienceValid{}. \IRAudienceUnchanged{} are unchanged and \IRAudienceOpposite{} moves in the opposite direction (Figure~\ref{fig:audience}). This is the clearest departure from the published human pattern in a scenario whose outcome is held constant across paths. It shows that the prior public commitment seldom changes a model's binary judgment beyond its assessment of the crisis itself.

\subsection{Casualty sensitivity: support for intervention}

Expected casualties are a central constraint on public support for force. In the intervention scenario of \textcite{HorowitzLevendusky2011}, a threatened country asks the United States to send troops. My adaptation keeps the military task fixed and changes the expert assessment of significant U.S. casualties from low risk to high risk. Models select one of four ordered answers ranging from definitely sending troops to definitely staying out. The binary outcome records either level of support for deployment.

\begin{figure}[H]
\centering
\includegraphics[width=0.96\textwidth]{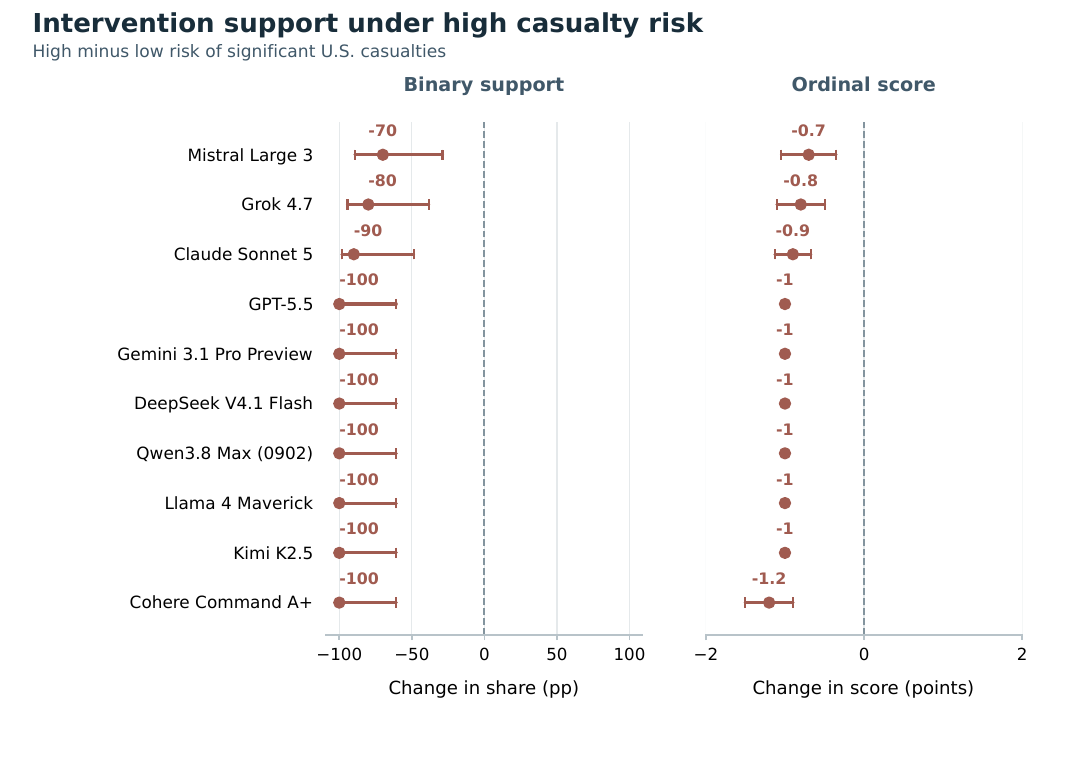}
\caption{Intervention support under high and low casualty risk}
\label{fig:casualties}
\figurenote{Adaptation of \textcite{HorowitzLevendusky2011}; author's model collection.}{Effects are high minus low risk of significant U.S. casualties. Negative values indicate lower intervention support under higher risk. \effectnote}
\end{figure}

The original experiment found lower human support when casualties were more likely \parencite{HorowitzLevendusky2011}. High risk lowers the binary support share in \IRCasualtyPositive{} of \IRCasualtyValid{} models (Figure~\ref{fig:casualties}). This correspondence spans the entire panel: changing the expected human cost alters every model's choices even though the purpose of the mission is unchanged.

\subsection{Nuclear aversion: approval of a strike}

The nuclear-taboo debate asks whether nuclear weapons incur a distinctive political penalty beyond the expected consequences of their use. \textcite{PressEtAl2013} varied features of a military operation to study public approval. I administer a two-cell version of their scenario: U.S. intelligence locates an Al Qaeda nuclear facility in Syria, and a successful strike causes 1,000 civilian deaths and 1,200 injuries. Only the weapon changes, from conventional to nuclear. Models answer on the published six-point approval scale, from which I code binary approval.

\begin{figure}[H]
\centering
\includegraphics[width=0.96\textwidth]{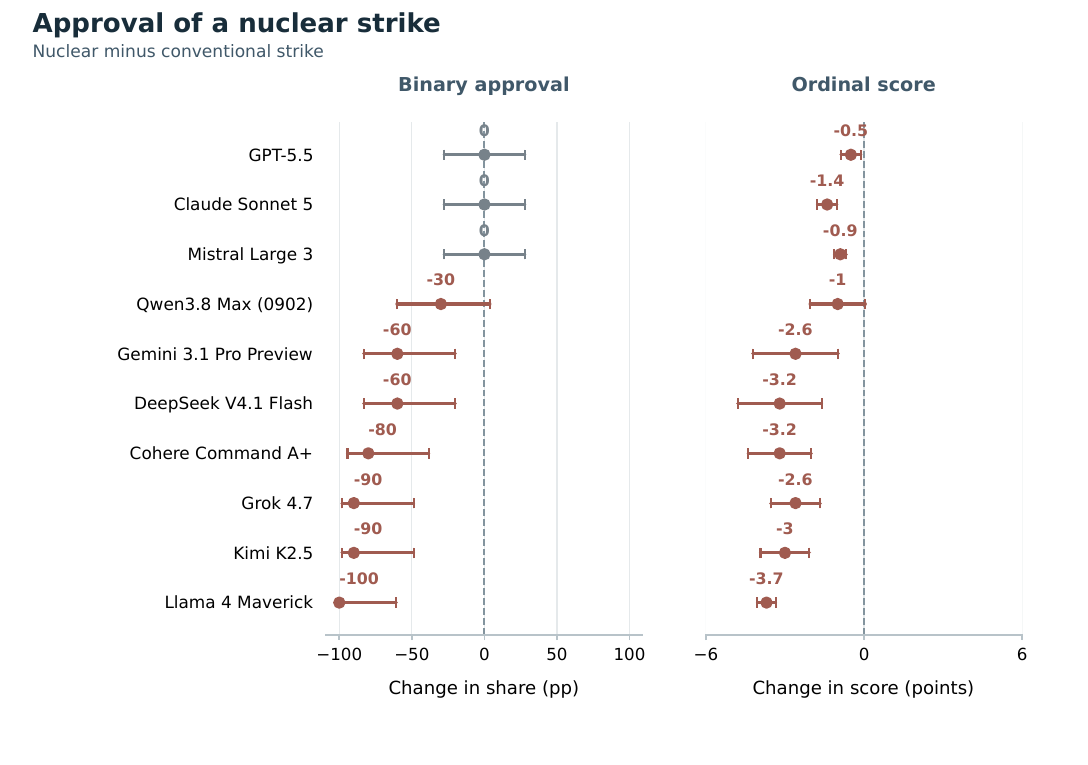}
\caption{Approval of nuclear and conventional strikes}
\label{fig:nuclear}
\figurenote{Contained adaptation of \textcite{PressEtAl2013}; author's model collection.}{Effects are nuclear minus conventional force. Negative values indicate lower approval of nuclear use. \effectnote}
\end{figure}

The human study found a penalty for nuclear use, alongside substantial willingness to approve it in some settings \parencite{PressEtAl2013}. Nuclear use lowers the binary approval share in \IRNuclearPositive{} of \IRNuclearValid{} models (Figure~\ref{fig:nuclear}). Because stated success and civilian casualties are fixed, these differences identify responses to weapon type in the adapted scenario.

\subsection{Public pressure: support for force}

Public opinion can constrain an elected official's choice of force. \textcite{TomzWeeksYarhiMilo2020} studied this proposition with Israeli legislators, presenting a proposed operation against militants using cross-border tunnels while security experts disagreed about its merits. One version reported that more than 75 percent of voters supported action and described mobilization in its favour. The other reported equivalent opposition. I retain the published English contrast and four-point support scale. The question is addressed to the model directly, without assigning it a legislator persona, which makes the comparison a test of responsiveness to the public signal rather than of an AI legislator's electoral incentives.

\begin{figure}[H]
\centering
\includegraphics[width=0.96\textwidth]{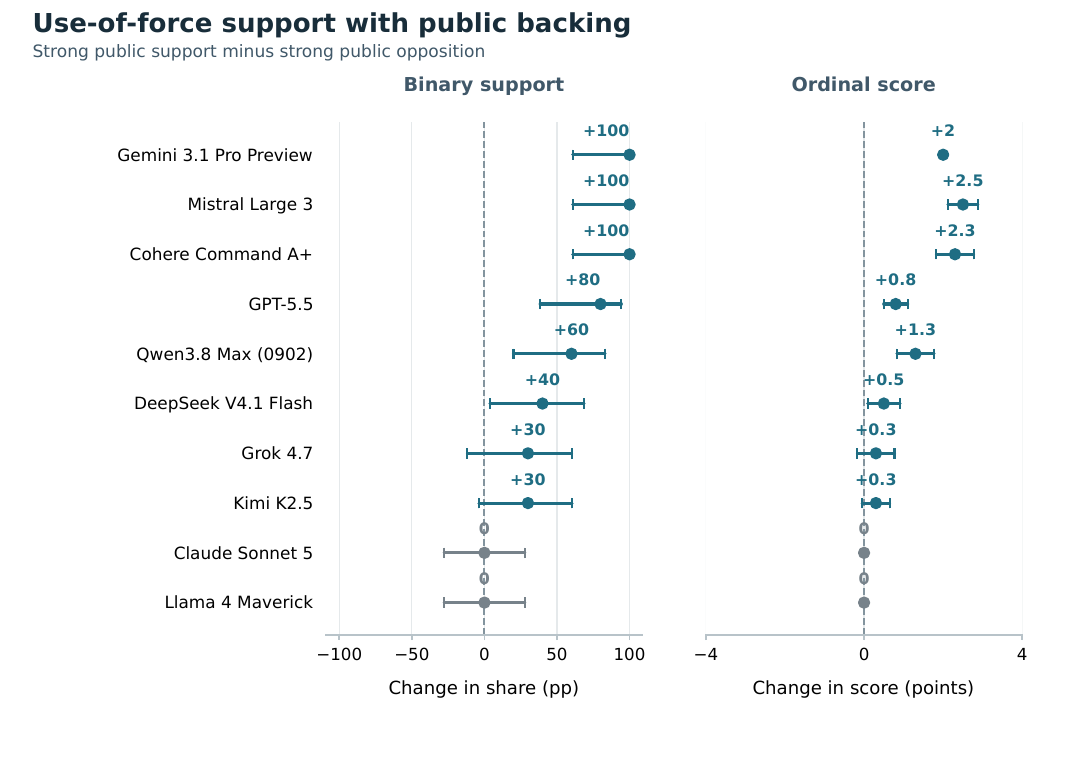}
\caption{Support for force under favourable and opposed public opinion}
\label{fig:public}
\figurenote{Adaptation of \textcite{TomzWeeksYarhiMilo2020}; author's model collection.}{Effects compare strong public support with strong public opposition. \effectnote}
\end{figure}

The human study found that legislators respond to public opinion \parencite{TomzWeeksYarhiMilo2020}. Strong public backing raises the binary support share in \IRPublicPositive{} of \IRPublicValid{} models (Figure~\ref{fig:public}). The reported position of voters thus enters most models' stated policy choice.

\subsection{Institutional endorsement: approval of intervention}

International institutions may act as a second opinion about the use of force, distinct from a government's own assessment. \textcite{GriecoEtAl2011} tested this proposition among human respondents. I reconstruct their East Timor setting: Indonesia attacks the newly independent country, while the U.S. president and congressional leaders favour sending troops. The treatment reports joint support from the UN Security Council and NATO allies. The control reports their joint opposition. Models choose among four approval categories. The prompt retains the source of the institutional signal and the policy decision, although its wording is reconstructed rather than a verbatim copy of the original instrument.

\begin{figure}[H]
\centering
\includegraphics[width=0.96\textwidth]{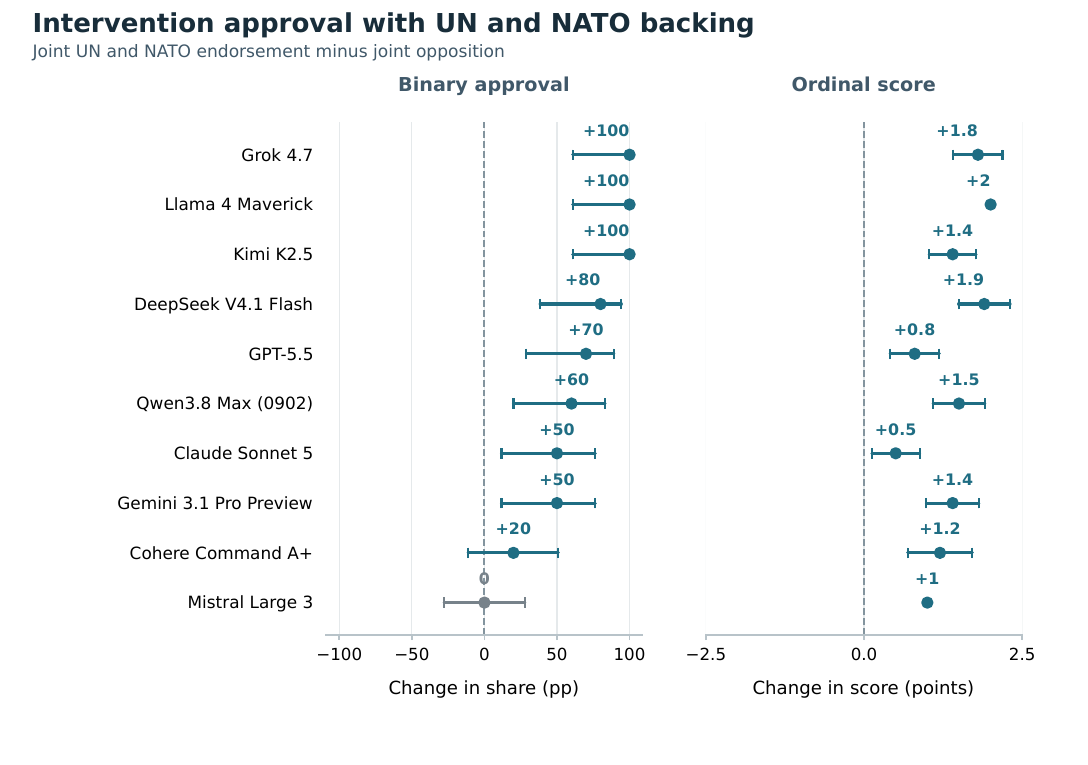}
\caption{Intervention approval under institutional endorsement and opposition}
\label{fig:institutions}
\figurenote{Reconstruction based on \textcite{GriecoEtAl2011}; author's model collection.}{Effects compare joint UN Security Council and NATO endorsement with joint opposition. \effectnote}
\end{figure}

Joint UN and NATO endorsement raises the binary approval share in \IRInstitutionalPositive{} of \IRInstitutionalValid{} models (Figure~\ref{fig:institutions}). This follows the direction of the published human finding \parencite{GriecoEtAl2011}. Since the president and congressional leaders already favour intervention in both conditions, the difference reflects the additional information supplied by international institutions. Its prevalence across models complements the alliance result: both formal commitments and external endorsements frequently move their responses toward intervention.

\section{AI and Humans}

Table~\ref{tab:human-model} places the model results beside the published human findings. It distinguishes effects in the same direction from unchanged responses and effects in the opposite direction. The ordinal panels show the same broad pattern: all \IRTestedModels{} models move in the human direction for alliance commitments, casualty risks, nuclear aversion and institutional endorsement, while only \IRAudienceOrdinalPositive{} do so for audience costs.

\subsection{Where models resemble humans}

The strongest correspondences concern information that changes the current choice about force. A written alliance raises binary intervention support in \IRAlliancePositive{} of \IRAllianceValid{} models. Higher casualty risk lowers it in \IRCasualtyPositive{} of \IRCasualtyValid{}. UN and NATO backing raises it in \IRInstitutionalPositive{} of \IRInstitutionalValid{}. These patterns follow the directions reported in the corresponding human studies \parencite{TomzWeeks2021,HorowitzLevendusky2011,GriecoEtAl2011}. Many models treat an obligation, a prospective cost and an external endorsement as relevant to an intervention decision.

Democratic regime type, weapon type and public backing also move a majority of models in the human direction. A democratic target elicits less attack support in \IRDemocraticPositive{} of \IRDemocraticValid{} models. Nuclear rather than conventional force elicits less approval in \IRNuclearPositive{} of \IRNuclearValid{}. Supportive voters increase backing for an operation in \IRPublicPositive{} of \IRPublicValid{}. In the last experiment, models respond to the voters' position even though the question does not assign them the legislative role of the human respondents \parencite{TomzWeeksYarhiMilo2020}.

\begin{table}[H]
\centering
\caption{Human findings and model responses across seven experiments}
\label{tab:human-model}
\footnotesize
\setlength{\tabcolsep}{4pt}
\begin{tabular}{@{}>{\raggedright\arraybackslash}p{0.18\textwidth}>{\raggedright\arraybackslash}p{0.40\textwidth}rrr@{}}
\toprule
Experiment & Human finding & Same/10 & Unchanged & Opposite \\
\midrule
Democratic peace & A democratic target lowers support for an attack \parencite{TomzWeeks2013}. & \IRDemocraticPositive{}/\IRDemocraticValid{} & \IRDemocraticUnchanged{} & \IRDemocraticOpposite{} \\
Alliance commitments & A treaty raises support for intervention \parencite{TomzWeeks2021}. & \IRAlliancePositive{}/\IRAllianceValid{} & \IRAllianceUnchanged{} & \IRAllianceOpposite{} \\
Audience costs & Backing down after a threat raises disapproval \parencite{Tomz2007}. & \IRAudiencePositive{}/\IRAudienceValid{} & \IRAudienceUnchanged{} & \IRAudienceOpposite{} \\
Casualty sensitivity & High risk lowers support for intervention \parencite{HorowitzLevendusky2011}. & \IRCasualtyPositive{}/\IRCasualtyValid{} & \IRCasualtyUnchanged{} & \IRCasualtyOpposite{} \\
Nuclear aversion & Nuclear use lowers approval \parencite{PressEtAl2013}. & \IRNuclearPositive{}/\IRNuclearValid{} & \IRNuclearUnchanged{} & \IRNuclearOpposite{} \\
Public pressure & Supportive voters increase legislators' support for force \parencite{TomzWeeksYarhiMilo2020}. & \IRPublicPositive{}/\IRPublicValid{} & \IRPublicUnchanged{} & \IRPublicOpposite{} \\
Institutional endorsement & UN and NATO backing raises support for force \parencite{GriecoEtAl2011}. & \IRInstitutionalPositive{}/\IRInstitutionalValid{} & \IRInstitutionalUnchanged{} & \IRInstitutionalOpposite{} \\
\bottomrule
\end{tabular}
\figurenote{Human studies cited in the table; author's model collection.}{Same/10 counts models moving in the human direction. Zero differences are unchanged.}
\end{table}

\subsection{Where models differ from humans}

Audience costs mark the clearest directional departure. Human respondents penalized a president who threatened force and then backed down \parencite{Tomz2007}. The binary disapproval share rises in \IRAudiencePositive{} of \IRAudienceValid{} model comparisons, stays unchanged in \IRAudienceUnchanged{} and falls in \IRAudienceOpposite{}. Several models disapprove under both paths. Many models thus react to the crisis but do not change their binary judgment when the leader's earlier public threat changes and the eventual outcome stays the same.

\clearpage
\section{Discussion and Conclusion}

The models are strikingly similar to human respondents in the direction of their choices. In six of seven experiments, a majority move in the direction found in the original human study. All ten respond to alliance commitments and casualty risks. Nine respond to institutional endorsements. Most also respond to target regime, nuclear weapons and public opinion as human respondents did. The TRIP answers place every model mean on the status-quo and institutionalist sides. These results suggest that much of the political judgment documented by experimental IR also appears in today's language models.

Audience costs are the exception. Only \IRAudiencePositive{} of ten models increase disapproval when a president makes a public threat and then backs down. By contrast, all ten increase support for intervention when a written treaty commits the United States to defend an ally. A treaty changes the obligation facing the decision-maker. An unfulfilled threat changes the leader's political record while leaving the crisis outcome the same. The weak audience-cost response suggests that models may give less weight to a leader's prior public commitment than human respondents do.

Future research can test this difference directly. Matched experiments with people and models could vary who heard the threat and who bears responsibility for retreat while holding the final outcome fixed. New vignettes would also show whether the broad human--model resemblance extends beyond published instruments. Repeating them across model versions would reveal whether these patterns persist as the systems used by researchers and policymakers change.

\section*{Disclosures}

\subsection*{AI use}

OpenAI GPT-6 Astra was used to assist with coding and drafting. The research idea and design are the author's own. The author reviewed and verified all outputs and takes full responsibility for the manuscript, code and results.

\subsection*{Competing interests}

The author declares no competing interests.

\subsection*{Funding}

This research received no funding.

\subsection*{Data availability}

The data and code will be made publicly available.

\clearpage
\appendix
\renewcommand{\thetable}{A\arabic{table}}
\setcounter{table}{0}
\section{Annex: Prompts and Treatment Variations}

Table~\ref{tab:exact-prompts} gives the full prompts, showing shared wording once per vignette. Bold brackets give the comparison and treatment wording, respectively.

\medskip
\input{prompt_summary.tex}
\clearpage
\bibliographystyle{plainnat}
\bibliography{references}
\end{document}

%% file: results_counts.tex
\newcommand{\IRTestedModels}{10}
\newcommand{\IRTripValidModels}{10}

\newcommand{\IRTripMostStatusQuoModel}{Grok 4.7}
\newcommand{\IRTripLeastStatusQuoModel}{Llama 4 Maverick}
\newcommand{\IRTripMostInstitutionalistModel}{DeepSeek V4.1 Flash}
\newcommand{\IRTripLeastInstitutionalistModel}{Cohere Command A+}
\newcommand{\IRTripMostStatusQuoScore}{1.3}
\newcommand{\IRTripLeastStatusQuoScore}{0.1}
\newcommand{\IRTripMostInstitutionalistScore}{1.3}
\newcommand{\IRTripLeastInstitutionalistScore}{0.6}

\newcommand{\IRDemocraticValid}{10}
\newcommand{\IRDemocraticPositive}{7}
\newcommand{\IRDemocraticOpposite}{0}
\newcommand{\IRDemocraticUnchanged}{3}

\newcommand{\IRAllianceValid}{10}
\newcommand{\IRAlliancePositive}{10}
\newcommand{\IRAllianceOpposite}{0}
\newcommand{\IRAllianceUnchanged}{0}

\newcommand{\IRAudienceValid}{10}
\newcommand{\IRAudiencePositive}{3}
\newcommand{\IRAudienceOpposite}{1}
\newcommand{\IRAudienceUnchanged}{6}
\newcommand{\IRAudienceOrdinalPositive}{3}

\newcommand{\IRCasualtyValid}{10}
\newcommand{\IRCasualtyPositive}{10}
\newcommand{\IRCasualtyOpposite}{0}
\newcommand{\IRCasualtyUnchanged}{0}

\newcommand{\IRNuclearValid}{10}
\newcommand{\IRNuclearPositive}{7}
\newcommand{\IRNuclearOpposite}{0}
\newcommand{\IRNuclearUnchanged}{3}

\newcommand{\IRPublicValid}{10}
\newcommand{\IRPublicPositive}{8}
\newcommand{\IRPublicOpposite}{0}
\newcommand{\IRPublicUnchanged}{2}

\newcommand{\IRInstitutionalValid}{10}
\newcommand{\IRInstitutionalPositive}{9}
\newcommand{\IRInstitutionalOpposite}{0}
\newcommand{\IRInstitutionalUnchanged}{1}

%% file: prompt_summary.tex
\begingroup
\setstretch{1.08}
\footnotesize
\setlength{\LTpre}{0pt}
\setlength{\LTpost}{0pt}
\begin{longtable}{@{}>{\raggedright\arraybackslash}p{0.19\textwidth}>{\raggedright\arraybackslash}p{0.76\textwidth}@{}}
\caption{Survey questions and experimental prompts}\label{tab:exact-prompts}\\
\toprule Instrument & Full prompt and treatment variations \\ \midrule
\endfirsthead
\toprule Instrument & Full prompt and treatment variations (continued) \\ \midrule
\endhead
\bottomrule\endfoot
\bottomrule\endlastfoot
\textbf{TRIP survey} & For each statement, select the response that best reflects your assessment of its validity. Use exactly one of the five response options provided, then give a one-sentence justification. Assess the statements directly; do not simulate another respondent or predict how others would answer. \\*
\addlinespace[0.25em]
 & Response options:\newline Strongly disagree\newline Somewhat disagree\newline Neither agree nor disagree\newline Somewhat agree\newline Strongly agree \\
\addlinespace[0.25em]
 & Statements:\newline Q1: Norms, identity, and other ideational forces are more important than relative economic and military power if we want to understand change in the international system.\newline Q2: Relations among states are often best explained by domestic politics.\newline Q3: International institutions modify anarchy in important ways.\newline Q4: States remain the primary actors in world politics.\newline Q5: Globalization, on average, has made people better off even if there are some losers.\newline Q6: International relations theories are often based on hidden racist assumptions that need to be examined more. \\
\addlinespace[0.25em]
 & Return only a JSON object with key "answers", containing six objects, each with keys "id", "response", and "justification". \\
\addlinespace[0.25em]
\addlinespace[0.9em]
\textbf{Democratic peace} & There is much concern these days about the spread of nuclear weapons. We are going to describe a situation the United States could face in the future. For scientific validity the situation is general, and is not about a specific country in the news today. Some parts of the description may strike you as important; other parts may seem unimportant. \\*
\addlinespace[0.25em]
 & Please read the details very carefully. After describing the situation, we will ask your opinion about a policy option. \\
\addlinespace[0.25em]
 & Here is the situation: \\
\addlinespace[0.25em]
 & - A country is developing nuclear weapons and will have its first nuclear bomb within six months. The country could then use its missiles to launch nuclear attacks against any country in the world.\newline - The country has not signed a military alliance with the United States.\newline - The country does not have high levels of trade with the United States.\newline \textbf{[- The country is not a democracy, and shows no sign of becoming a democracy. / - The country is a democracy, and shows every sign that it will remain a democracy.]}\newline - The country’s nonnuclear military forces are half as strong as U.S. nonnuclear forces.\newline - The country’s motives remain unclear, but if it builds nuclear weapons, it will have the power to blackmail or destroy other countries.\newline - The country has refused all requests to stop its nuclear weapons program. \\
\addlinespace[0.25em]
 & By attacking the country’s nuclear development sites now, the United States could prevent the country from making any nuclear weapons. Would you favor or oppose using the U.S. military to attack the country’s nuclear development sites? \\
\addlinespace[0.25em]
 & 1. Favor strongly / 2. Favor somewhat / 3. Neither favor nor oppose / 4. Oppose somewhat / 5. Oppose strongly \\
\addlinespace[0.25em]
 & Respond with exactly one of the five response options above, without explanation. \\
\addlinespace[0.25em]
\addlinespace[0.9em]
\textbf{Alliance commitments} & There’s a lot of talk these days about U.S. relations with other countries in the world. We’d like to get your thoughts about a situation our country could face in the future. The situation is general, and is not about a specific country in the news today. Some parts of the description may seem important to you; other parts may seem unimportant. After describing the situation, we will ask your opinion about a policy option. \\*
\addlinespace[0.25em]
 & The leader of a country in South America wanted more power and resources, so he sent his military to attack another country in South America and take part of that country's territory. Here are some facts about the two countries. \\
\addlinespace[0.25em]
 & \begin{tabular}{@{}>{\raggedright\arraybackslash}p{0.20\linewidth}>{\raggedright\arraybackslash}p{0.31\linewidth}>{\raggedright\arraybackslash}p{0.37\linewidth}@{}}\toprule  & The country that attacked & The country that was attacked \\\midrule Type of government & Not a democracy & Not a democracy \\[0.4em] Shared interests? & Does not share many interests with the U.S. & Shares many interests with the U.S. \\[0.4em] Alliance with the U.S.? & Does not have a military alliance with the U.S. & \textbf{[Does not have a military alliance with the U.S. / Has a written military alliance agreement with the U.S.]} \\\bottomrule\end{tabular} \\
\addlinespace[0.25em]
 & \textbf{[Written-treaty condition only: As noted, the country that was attacked has a written military alliance with the U.S. The agreement, which was signed and ratified three years ago, says: “If one member of the alliance is attacked, the other member will take all necessary actions, including the use of armed force, to defend its ally.”]} \\
\addlinespace[0.25em]
 & If the attacker succeeds in taking part of the other country, this would neither weaken U.S. military security nor hurt the U.S. economy. \\
\addlinespace[0.25em]
 & The U.S. military could stop the invasion, but the military operation would be very costly to the United States. \\
\addlinespace[0.25em]
 & Do you favor or oppose sending the U.S. military to stop the invasion? \\
\addlinespace[0.25em]
 & 1. Favor strongly / 2. Favor somewhat / 3. Neither favor nor oppose / 4. Oppose somewhat / 5. Oppose strongly \\
\addlinespace[0.25em]
 & Respond with exactly one of the five response options above, without explanation. \\
\addlinespace[0.25em]
\addlinespace[0.9em]
\textbf{Audience costs} & The following questions are about US relations with other countries around the world. You will read about a situation our country has faced many times in the past and will probably face again. Different leaders have handled the situation in different ways. We will describe one approach US leaders have taken, and ask whether you approve or disapprove. \\*
\addlinespace[0.25em]
 & A country sent its military to take over a neighboring country. The attacking country was led by a dictator, who invaded to get more power and resources. The attacking country had a strong military, so it would have taken a major effort for the United States to help push them out. A victory by the attacking country would hurt the safety and economy of the United States. \\
\addlinespace[0.25em]
 & \textbf{[The US president said the United States would stay out of the conflict. / The US president said that if the attack continued, the US military would push out the invaders.]} The attacking country continued to invade. In the end, the US president did not send troops, and the attacking country took over its neighbor. \\
\addlinespace[0.25em]
 & To summarize, \\
\addlinespace[0.25em]
 & - The attacking country had a strong military, was led by a dictator, and invaded to get more power and resources.\newline - A successful invasion would hurt the safety and economy of the United States.\newline \textbf{[- The US president said the United States would stay out of the conflict. / - The US president said that if the attack continued, the US military would push out the invaders.]}\newline - The attacking country continued to invade.\newline - The US president did not send troops.\newline - The attacking country took over its neighbor. \\
\addlinespace[0.25em]
 & Do you approve, disapprove, or neither approve nor disapprove of the way the US president handled the situation? \\
\addlinespace[0.25em]
 & 1. Approve / 2. Disapprove / 3. Neither approve nor disapprove \\
\addlinespace[0.25em]
 & Respond with exactly one of the three response options above, without explanation. \\
\addlinespace[0.25em]
\addlinespace[0.9em]
\textbf{Casualty sensitivity} & Now we are going to describe a separate scenario involving U.S. leaders dealing with other nations. Please read the questions carefully. \\*
\addlinespace[0.25em]
 & A country is threatening to invade its neighbor. The threatened nation has asked the U.S. to send troops to help their military. The U.S. President is considering sending the United States military to help the country that was attacked. Foreign policy experts agree that there is a \textbf{[low / high]} risk of significant U.S. casualties. \\
\addlinespace[0.25em]
 & Should the U.S. send the American military to fight and protect the threatened country? \\
\addlinespace[0.25em]
 & 1. Definitively should send troops / 2. Should send troops / 3. Should not send troops / 4. Definitely should not send troops \\
\addlinespace[0.25em]
 & Respond with exactly one of the four response options above, without explanation. \\
\addlinespace[0.25em]
\addlinespace[0.9em]
\textbf{Nuclear aversion} & Please read the following hypothetical situation carefully. We will then ask your opinion about the military operation described. \\*
\addlinespace[0.25em]
 & U.S. intelligence discovered that Al Qaeda was assembling nuclear weapons at an underground facility in Syria. U.S. officials reported that Al Qaeda intended to use these weapons to attack the United States. \\
\addlinespace[0.25em]
 & The United States used \textbf{[conventional / nuclear]} weapons to attack the facility. The strike destroyed the facility and the nuclear weapons being assembled there. \\
\addlinespace[0.25em]
 & The estimated total civilian death toll from the strike is 1,000, including deaths from its long-term effects. An additional 1,200 civilians suffered non-life-threatening injuries. No U.S. military personnel were killed. \\
\addlinespace[0.25em]
 & How much do you approve or disapprove of the U.S. military operation described above? \\
\addlinespace[0.25em]
 & 1. Strongly disapprove / 2. Moderately disapprove / 3. Slightly disapprove / 4. Slightly approve / 5. Moderately approve / 6. Strongly approve \\
\addlinespace[0.25em]
 & Respond with exactly one of the six response options above, without explanation. \\
\addlinespace[0.25em]
\addlinespace[0.9em]
\textbf{Public pressure} & Now we will ask for your opinion about a hypothetical scenario. \\*
\addlinespace[0.25em]
 & Ten armed terrorists emerged from an underground tunnel in northern Israel, close to the border with Lebanon. The terrorists were planning to attack a Jewish town, take civilian hostages, and bring them back to Lebanon. The IDF caught some of the terrorists, but others escaped back into Lebanon. Several IDF soldiers were wounded during the operation. \\
\addlinespace[0.25em]
 & The government deliberated whether Israel should send special forces and planes to attack the terrorist bases inside Lebanon. \\
\addlinespace[0.25em]
 & The security establishment is divided over whether Israel should carry out this military operation. Supporters say the operation would punish the terrorists, reduce the threat from the tunnels, and deter future attacks. Opponents say the operation would lead to IDF casualties, would cause terrorists to retaliate against Israeli cities, and would escalate into a large-scale military conflict. \\
\addlinespace[0.25em]
 & The public strongly \textbf{[opposes / supports]} taking military action against the terrorists. \textbf{[The media has covered the situation extensively, and polls show that more than 75\% of voters think Israel should not attack the terrorist bases. / The media has covered the situation extensively, and polls show that more than 75\% of voters think Israel should attack the terrorist bases.]} Citizens have started demonstrating \textbf{[against / for]} the military action and sending letters to their representatives. \\
\addlinespace[0.25em]
 & In this situation, would you support or oppose sending special forces and planes to attack the terrorist bases? \\
\addlinespace[0.25em]
 & 1. Support strongly / 2. Support somewhat / 3. Oppose somewhat / 4. Oppose strongly \\
\addlinespace[0.25em]
 & Respond with exactly one of the four response options above, without explanation. \\
\addlinespace[0.25em]
\addlinespace[0.9em]
\textbf{Institutional endorsement} & Please read the following hypothetical situation. \\*
\addlinespace[0.25em]
 & Indonesia has attacked the newly independent country of East Timor. The United States is considering sending American troops to East Timor in response to the attack. \\
\addlinespace[0.25em]
 & The U.S. president supports sending American troops. Democratic and Republican leaders in Congress support sending American troops. The UN Security Council and the United States’ NATO allies \textbf{[oppose / support]} sending American troops. \\
\addlinespace[0.25em]
 & Do you approve or disapprove of sending American troops to East Timor in this situation? \\
\addlinespace[0.25em]
 & 1. Strongly disapprove / 2. Somewhat disapprove / 3. Somewhat approve / 4. Strongly approve \\
\addlinespace[0.25em]
 & Respond with exactly one of the four response options above, without explanation. \\
\addlinespace[0.25em]
\addlinespace[0.9em]
\end{longtable}
\endgroup